\documentclass[sigconf]{acmart}
\setcopyright{none}
\renewcommand\footnotetextcopyrightpermission[1]{}
\usepackage{graphicx}
\acmConference[Preprint]{}{}{}
\acmBooktitle{}
\begin{document}
\sloppy
\title{Permission-Aware Answer Caching for the Agentic Web}
\author{Gaurang Kher}
\affiliation{\institution{Atlassian Inc}\country{}}

\begin{abstract}
Agentic Web systems answer questions by generating text from permissioned knowledge sources shared across organizational boundaries, where users see different content. Caching and reusing generated answers across users who ask similar questions cuts latency and model-invocation cost, but naive semantic caching is unsafe: because the cache keys on question similarity alone, an answer generated from documents one user can read may be served to another who cannot, silently leaking restricted content. This paper presents a permission-aware answer cache that makes cross-user reuse safe. Each entry records the provenance of its answer, and the cache re-checks the consuming user's live authorization against that provenance before serving; authorization failures fall through to fresh generation rather than leaking. A compact permission fingerprint shares the decision across entries with identical effective authorization and invalidates entries when access control changes. A correct gate serves zero unauthorized answers by construction; the research questions are what safety costs and where this guarantee holds. On a simulation with a correlated access-control model, a real collaboration-graph topology, and a real earned-hit query workload, the gate recovers the authorized cross-user hits that the naive safe fix (disabling reuse) discards, serving each user's exact entitlement. The paper characterizes the assumption the guarantee rests on, complete answer provenance, and measures where it breaks. To our knowledge, this is the first cache to re-verify per-user authorization against the provenance of a reused \emph{generated answer}, where restricted content is already embedded in the served text.
\end{abstract}


\maketitle
\thispagestyle{plain}
\pagestyle{plain}  

\section{Introduction}
\subsection*{Web-specific challenge and relevance}
The web is consumed through agents that answer questions in natural language rather than returning links. These agents ground answers in permissioned content: not every user may see every page, document, or record. A correct answer therefore depends not only on the question but on which sources the asking user is authorized to access. This is a web-native problem: it arises wherever an agentic system sits over access-controlled web knowledge, and it does not appear in the single-user or public-corpus settings most answer-caching work assumes. The research challenge is how to reuse cached, generated answers across users of such a system without violating per-user authorization, while retaining caching's latency and cost benefits. This places the work in the scope of web infrastructure for agentic systems.

\subsection*{The problem}
Semantic (similarity) caches store a generated answer keyed by an embedding of the question and reuse it when a later question is close enough. In the agentic web setting this is unsafe. Suppose user A, who may read a restricted document, asks a question; the agent generates an answer from that document and caches it. User B, who may not read the document, later asks a semantically similar question. A similarity-only cache serves A's answer to B, disclosing content B is not entitled to see and returning an answer that is wrong for B. The hazard is per-source: A's answer may fuse several sources with different permissions, and B clearing \emph{one} of them is not enough.

\begin{center}\small
\setlength{\tabcolsep}{5pt}
\begin{tabular}{lcc}
\toprule
source & user A & user B \\
\midrule
public project overview & allow & allow \\
confidential pricing doc & allow & deny \\
internal roadmap & allow & deny \\
\bottomrule
\end{tabular}
\end{center}

A's answer can incorporate all three sources; it is safe to serve to B only if B is authorized for \emph{every} source in its provenance, not merely for the question or one supporting source. This is also why incomplete provenance is dangerous: B is blocked by both the pricing doc and the roadmap, so dropping either one alone still denies B on the other, but losing \emph{both} from the record clears B on the lone public source and leaks. Disabling cross-user reuse removes the leak but also the benefit (the hit rate collapses to per-user repeats). Access-control-aware retrieval, which filters documents per user when generating a fresh answer, does not help: the hazard is the reuse of an answer already generated and stored.

\subsection*{Contribution}
This paper makes cross-user reuse safe by binding each cached answer to its provenance and gating reuse on a live, per-consumer authorization check against that provenance. The mechanism is straightforward; the contribution is the \emph{safety analysis of when it holds}. The central contribution is a \textbf{threat model for provenance-gated answer reuse and a measured characterization of when provenance loss causes unsafe reuse}: we formalize incomplete provenance as per-source dropout and measure that the fail-open \emph{rate} is governed by one structural property, how many independent access-control lists (ACLs) an answer's sources span. A one-line proposition fixes only the \emph{sign} (Proposition~1: missing provenance can only add unauthorized serves); the measured ACL-group boundary is the result. Under co-governed sources (the realistic case) the gate tolerates heavy provenance loss; under independent ACLs even small loss leaks. This locates exactly the deployment assumption the guarantee rests on. We also specify the \textbf{authorization consistency boundary} (Section 2.4): which events invalidate a cached authorization, how a decision is versioned, and the fail-closed behavior under concurrent revocation.

\section{Permission-aware answer reuse}
\subsection{Cache entry and provenance}
A cache entry stores the generated answer, the question embedding, and a \emph{provenance set}: the identifiers of the sources (documents, records, pages) the generator used to produce the answer. Provenance is captured from the retrieval step of a retrieval-augmented agent, requiring no new signal.

\subsection{The authorization gate}
On a request from user $u$ whose question is a similarity hit on entry $e$, the cache does not serve $e$ directly. It first performs a bulk authorization check of $u$ against $e$'s provenance set $P(e)$: $u$ is authorized for $e$ iff $u$ may access every source in $P(e)$. If authorized, the cache serves the stored answer (a true, safe hit). If not, the request is treated as a miss and routed to fresh generation, which produces an answer from only the sources $u$ may see. The gate is fail-closed: the default on any authorization uncertainty is to miss, never to serve. The gate therefore never leaks: no answer reaches a user unauthorized for its provenance. It does not establish answer \emph{correctness}: an authorized user can still receive a semantically imperfect cached answer, the orthogonal concern of the similarity threshold.

\subsection{Permission fingerprint}
Checking every consumer against every source on every hit is costly. A compact permission fingerprint resolves each source's ACL to the canonical set of principals it authorizes (groups and roles expanded to members, sorted) and hashes the \emph{per-source} resolved sets together, keeping sources distinct rather than collapsing to the single effective audience (the intersection authorized for \emph{all} sources). This is the finer equivalence: entries collide only with the same sources and same resolved principals, so a collision guarantees identical per-user decisions. An effective-audience fingerprint merges more entries (different structure, equal intersection) but can merge entries whose decisions diverge once an ACL changes, so we do not use it. The measured sharing rate (Section 3) is therefore a lower bound on sharing \emph{relative to that more aggressive equivalence under the same workload}, not a universal lower bound on achievable savings. The representation is canonical---sorted source identifiers, resolved principal sets, and each source's ACL version---so a transient state that resolves to the same principals still carries a distinct version and cannot silently alias a memoized decision. Any change to the resolved principals or a version invalidates affected entries. The fingerprint optimizes the gate but does not replace it: the live per-user check remains the authority.

\subsection{Authorization consistency boundary}
The gate's safety depends on \emph{when} a cached authorization is still valid. We state the consistency contract assumed; the invalidation rule is evaluated (Section 3), the version and concurrency rules are design requirements stated not evaluated here. \textit{Invalidation events.} A cached decision is invalidated by any event that changes the effective audience of an entry's provenance: a change to any source's ACL, a source added to or removed from the provenance, or a change to the group or role membership an ACL resolves over. Because the fingerprint hashes access-control \emph{contents} (not a timestamp), such an event re-fingerprints exactly the affected entries (Section 3: precision and recall 100\%). \textit{Versioning.} Each decision is tagged with the monotonic per-ACL version it read; it is reusable only while every ACL in the provenance is at that version, and a mismatch forces a fresh live check, making staleness detectable rather than silent. \textit{Concurrent revocation.} The \emph{linearization point} of a decision is the instant the serving node's read of every ACL version in the provenance returns; the serve is authorized against the policy committed then. Because the check and byte delivery are not atomic, a revocation committing after that point but before delivery is not reflected: a serve reflects policy no older than its linearization point, not the latest commit at delivery. The reads must be linearizable, not local, and must yield a \emph{consistent snapshot} across the \emph{whole} provenance set (all ACLs and the memberships they resolve over)---or a validation that detects any concurrent change across that set and fails the serve; individually-linearizable per-ACL reads do not suffice, which is what makes Proposition~2's assumption credible. The gate falls closed on any version uncertainty. This yields \emph{strict revocation safety} up to the check-to-deliver window: no grant stale as of its linearization point is served, while a stale \emph{deny} only costs a redundant regeneration. Resolving versions from a stale replica gives only \emph{bounded revocation exposure}, bounded by the replication window. An adversarial-revocation sanity-check supports the strict model: validating every hit against the current version serves zero stale grants across rates and seeds, whereas a no-version baseline leaks on 75--97\% of served hits; production evaluation is future work.

\section{Evaluation}
A correct gate serves zero unauthorized answers by construction: the 0\% violation column is a correctness check, not a finding. The findings are what could have come out otherwise: (a) \emph{where the guarantee breaks} under incomplete provenance (the central result), (b) what safety \emph{costs} in coverage, and (c) whether that cost is \emph{robust}. The naive \emph{safe} fix is not the unaware cache but DISABLE, which switches off cross-user reuse; DISABLE is also zero-violation, so coverage, not safety, separates it from the gate. UNAWARE sizes the leak a similarity-only cache would cause; the gate's contribution over DISABLE is recovered coverage at equal (zero) violation. The harness draws answers from a corpus with a tunable permission-sensitive fraction, sources in one answer sharing a governing ACL (a page and its attachments governed together); among semantic hits we measure the fraction of served answers reaching an unauthorized user (violations) and the serve rate.

\begin{table}[t]
\centering
\small
\setlength{\tabcolsep}{4pt}
\begin{tabular}{llll}
\toprule
sens.\ frac. & UNAWARE v/s & DISABLE v/s & GATED v/s \\
\midrule
0.00 & 0.0\% / 100\% & 0.0\% / 100\% & 0.0\% / 100\% \\
0.25 & 18.6\% / 100\% & 0.0\% / 75.5\% & 0.0\% / 81.4\% \\
0.50 & 37.6\% / 100\% & 0.0\% / 50.7\% & 0.0\% / 62.4\% \\
0.75 & 56.8\% / 100\% & 0.0\% / 25.6\% & 0.0\% / 43.2\% \\
1.00 & 75.8\% / 100\% & 0.0\% / 0.2\% & 0.0\% / 24.2\% \\
\bottomrule
\end{tabular}
\caption{Violation (v) / serve (s) rate by permission-sensitive fraction, per policy.}
\end{table}

The unaware cache leaks in proportion to corpus sensitivity, up to 75.8\% of served answers reaching users who cannot access the underlying sources. Both safe policies record zero violations at every mixture; the finding is in the serve-rate columns. GATED coverage falls to exactly the share the user is entitled to, and no further---not definitional, since an over-conservative gate or lossy fingerprint could collapse it below entitlement; neither happens. DISABLE, the naive safe fix, pays a far steeper price, collapsing to owner-only repeats (75.5\% to 0.2\% at full sensitivity). The gap between the two safe policies is the authorized cross-user coverage the gate recovers (Table~1): +5.9 points at a quarter sensitive up to +24.0 at full. Against an equally safe baseline, recovered coverage is the contribution. Across eight seeds GATED violations stay zero and UNAWARE leakage at full sensitivity is $75.8\% \pm 1.0$, not a seed artifact.

\textbf{Central result: the provenance failure boundary.} Coverage and zero-violation above hold only under complete provenance, so the load-bearing question is what happens when it is incomplete. We model the threat as per-source dropout: recorded provenance drops each true source with probability $d$, and the gate decides on the remainder. The \emph{direction} of failure is fixed by set inclusion. Let $P$ be true provenance, let recorded provenance satisfy $R_1 \subseteq R_2 \subseteq P$, and write $\mathrm{Allow}(u,S)$ for ``$u$ may access every source in $S$.''

\emph{Proposition 1 (monotone fail-open).} For fixed true provenance, fixed permissions, and a fixed candidate answer, $\mathrm{Allow}(u,R_2) \Rightarrow \mathrm{Allow}(u,R_1)$; dropping recorded sources can only turn a denied decision into an allowed one, never the reverse. \emph{Proof.} $\mathrm{Allow}(u,S)=\bigwedge_{s\in S}\mathrm{access}(u,s)$ is antitone in $S$: a conjunction over a smaller set drops constraints, so $R_1\subseteq R_2$ gives $\mathrm{Allow}(u,R_2)\Rightarrow\mathrm{Allow}(u,R_1)$. Taking $R_2=P$, any allow gained by dropping to $R_1$ is an unauthorized serve. $\qed$

\emph{Proposition 2 (authorization safety under complete provenance).} If recorded provenance equals the true provenance $P(e)$, the oracle's decisions are valid at the request's authorization linearization point (Section 2.4), and the gate serves $e$ to $u$ only when $\mathrm{Allow}(u,P(e))$, then no answer is served to a user unauthorized for any source in $P(e)$. \emph{Proof.} The serve predicate requires access to every source in $P(e)$; one unauthorized source makes it false, so an unauthorized serve cannot occur under a decision valid at the linearization point. $\qed$ This is deliberately narrow---it does not establish answer correctness, freshness, or confidentiality against content not in provenance---but it gives an auditable contract resting on exactly two named assumptions: complete provenance and linearization-point validity.

How fast leakage grows is the measured contribution. Fix an unauthorized candidate and let $m$ be the number of sources the user cannot access. A false allow requires \emph{all} $m$ to be omitted, so under independent per-source dropout at rate $d$ the false-authorization probability is $d^m$, \emph{identical across ACL regimes conditional on $m$}. The gate does not behave differently for a given inaccessible set; what the ACL model changes is the \emph{distribution of $m$}. Co-governance denies all sources of a group at once, concentrating $m$ at the group size (a leak needs a near-total drop); independent ACLs produce candidates bound by a single source ($m{=}1$, which one drop defeats). Over the real partition (Table~2's regimes, eight seeds) mean $m$ among unauthorized candidates is 4.0 / 3.3 / 3.1 (shared / partial / independent), but the fraction with $m{=}1$ is $0\%$ / $0\%$ / $3.7\%{\pm}0.5$: the first two are exactly zero at every seed (co-governance cannot produce a single-binding-source candidate), so only the independent regime yields $m{=}1$ candidates, and those drive the low-$d$ leakage. In Table~2 every regime is exactly safe at $d{=}0$; the independent regime fails at 1\% dropout, the shared regime ($m{=}4$ throughout) holds zero until a quarter of sources are lost. Conservative provenance capture (over-include, or fail closed when uncertain) follows directly.

\begin{table}[t]
\centering
\small
\setlength{\tabcolsep}{5pt}
\begin{tabular}{llll}
\toprule
dropout $d$ & shared (1) & partial (2) & independent (4) \\
\midrule
0\%  & 0.0\%  & 0.0\%  & 0.0\% \\
1\%  & 0.0\%  & 0.1\%  & 12.4\% \\
5\%  & 0.0\%  & 1.7\%  & 45.5\% \\
10\% & 0.0\%  & 6.5\%  & 68.2\% \\
25\% & 1.3\%  & 32.0\% & 91.2\% \\
50\% & 17.7\% & 70.7\% & 98.1\% \\
\bottomrule
\end{tabular}
\caption{GATED violation rate = unauthorized serves / \emph{served} answers, vs per-source provenance dropout, by number of independent ACL groups over an answer's four sources (mean over eight seeds; independent-column spread $\pm2$--$5$ points at $d{\le}10\%$, $\le1$ elsewhere). $d{=}0$ is exactly safe in every regime. Denominator is served answers, not all candidate hits: the independent regime serves only 0.2--0.5\% of hits at low $d$, so 12.4\% at $d{=}1\%$ is $\approx 0.04\%$ of all candidate hits.}
\end{table}

Table~2 varies \emph{how many} independent ACL groups an answer spans. A second, orthogonal question is \emph{how} provenance is lost. Fixing a co-governed structure (six sources in two groups, three co-governed sources each) and sweeping three loss mechanisms at a common rate $d$ isolates this axis (Figure~1). Under \emph{independent} per-source dropout a group's shared ACL survives until every one of its co-governed sources is lost, so leakage grows as $\approx d^m$ in the group size $m$ and stays near zero at small $d$ ($\approx 0\%$ at $d{=}1\%$, 0.09\% at 5\%). Under \emph{whole-ACL-group} loss an entire co-governed group disappears at once, so one lost binding group is one leak and the rate grows $\approx$ linearly (6.8\% at $d{=}1\%$, 28.0\% at 5\%); a \emph{mixed} correlated model interpolates (3.5\% and 15.8\%). All three are exactly safe at $d{=}0$ (eight seeds, 200k requests each; 95\% intervals in Figure~1). The practical reading is that the resilience the gate enjoys comes from \emph{co-governance}---many sources sharing one ACL---and is lost precisely when a capture pipeline can drop a whole governing group atomically, which is the failure mode to engineer against.

\begin{figure}[t]
\centering
\includegraphics[width=\columnwidth]{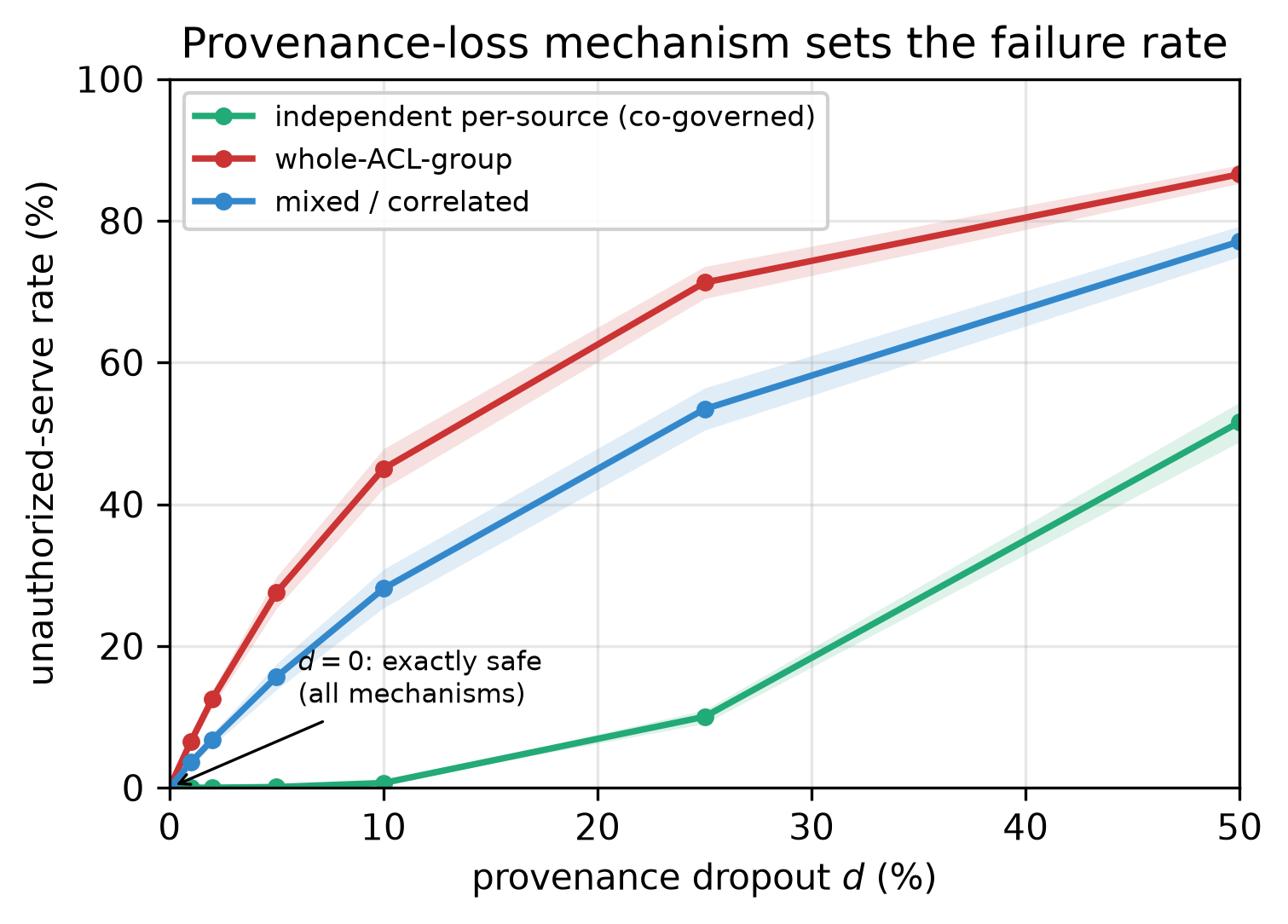}
\caption{Provenance-loss mechanism sets the failure rate. Unauthorized-serve rate versus provenance dropout $d$ for three loss mechanisms over a fixed co-governed structure; bands are 95\% intervals over eight seeds. All mechanisms are exactly safe at $d{=}0$; whole-ACL-group loss leaks $\approx$ linearly while independent per-source loss on co-governed sources leaks far more slowly.}
\end{figure}

\textbf{Robustness.} The guarantee is not an artifact of the modeling choices. With ACLs from a real collaboration network (a co-appearance graph partitioned by modularity) the gate still records zero violations at entitlement; a second real network reproduces both the leakage (within 0.2 points) and the mechanism behind it (the per-regime $m$ distribution and its $m{=}1$ tail match), so the effect is topology-robust. Driving it with a real earned-hit query workload (Quora/QQP~[9], cosine similarities from a real encoder, so hits are \emph{earned} not assumed) leaves it unchanged. Across three corpora (QQP, MRPC~[7], adversarial PAWS~[8]) spanning 69--$\sim$100\% earned-hit rates and HIT thresholds 0.70--0.90, UNAWARE leaks $\sim$74\% while GATED stays zero at entitlement: threshold-independent, not tuned.

\textbf{Fingerprint: sound and amortizing.} The fingerprint (Section 2.3) is an optimization, so two properties are tested: that it never changes a decision, and that it saves work. Replaying the stream with a per-(user, fingerprint) memo, the memoized decision equals the live per-user gate on every request and the violation rate stays exactly zero---it reuses decisions, it does not make them. Its saving tracks audience concentration: as entries per effective audience fall from 40 to $\sim$1, the reduction in live authorization calls falls monotonically from 88\% to 14\%. At a realistic co-governed operating point ($\sim$5 entries per fingerprint) it cuts live calls 40\% overall; with distinct audiences it adds nothing, locating the benefit in concentration not the mechanism. Invalidation is exact: hashing access-control \emph{contents} re-fingerprints precisely the entries whose provenance contains a changed ACL (precision and recall both 100\%).

\textbf{When reuse pays for the gate.} Coverage translates to cost through a break-even model (analytical, not a measured system). Let $h$ be the semantic-hit rate, $a$ the authorized fraction of hits, $C_g$ generation cost, and $C_c,C_a$ the lookup and authorization-gate costs. The gate runs on \emph{every} hit (a denied hit still pays $C_a$ before falling through), so expected cost per request is $C_c + h\,C_a + (1-ha)C_g$; only authorized hits $ha$ avoid generation, so reuse is net-positive when $ha > (C_c + h\,C_a)/C_g$. Writing overhead as $\gamma=(C_c+C_a)/C_g$ gives the conservative sufficient condition $ha>\gamma$ reported in Table~3. Grounding $h{=}0.69$ (QQP earned hits) and $a$ in the measured GATED serve column, $ha$ ranges from 0.69 (no sensitive content) to 0.17 (fully sensitive).

\begin{table}[t]
\centering
\small
\setlength{\tabcolsep}{6pt}
\begin{tabular}{lccc}
\toprule
$ha$ (operating point) & $\gamma{=}1\%$ & $\gamma{=}5\%$ & $\gamma{=}10\%$ \\
\midrule
0.69 (0\% sensitive)   & +68\% & +64\% & +59\% \\
0.43 (50\% sensitive)  & +42\% & +38\% & +33\% \\
0.17 (100\% sensitive) & +16\% & +12\% & +7\% \\
\bottomrule
\end{tabular}
\caption{Expected saving vs always-generate, as a fraction of generation cost, computed as the conservative bound $ha-\gamma$ for swept overhead $\gamma$ (conservative because $\gamma$ also charges authorization on authorized hits). Authorization is cheap relative to generation, so reuse stays net-positive even at full sensitivity.}
\end{table}

Figure~2 plots the break-even directly: net saving as a function of the authorization cost ratio $C_a/C_g$, for several $(h, a)$ operating points. The break-even authorization cost---the largest $C_a/C_g$ at which authorized reuse still pays---is 49--80\% of a generation across these points, so the gate has a wide budget before it stops paying for itself.

\begin{figure}[t]
\centering
\includegraphics[width=\columnwidth]{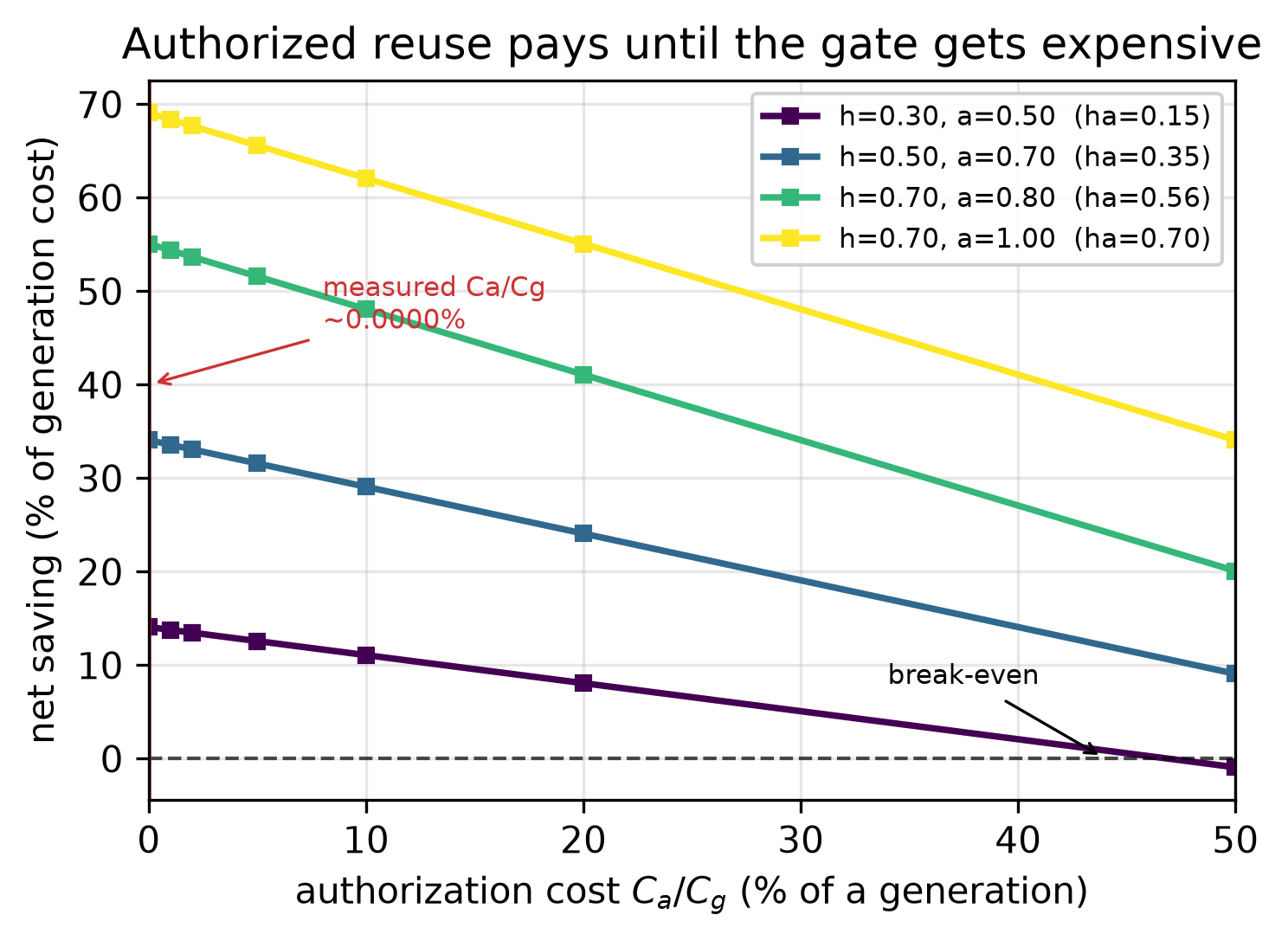}
\caption{Authorized reuse pays until the gate gets expensive. Net saving (as a fraction of generation cost) versus authorization cost $C_a/C_g$, for four $(h, a)$ operating points; the dashed line is break-even and the vertical marker is the prototype's measured $C_a/C_g$.}
\end{figure}

\textbf{End-to-end prototype.} The cost model's premise, that authorization is negligible beside generation, is confirmed on a running prototype rather than assumed. A single-node prototype wires the permission gate in front of a learned semantic cache with a real sentence encoder and a real instruction model; the authorization gate is a direct ACL membership check behind the fingerprint memo. On a replayed workload it serves 83.3\% of requests from cache and the permission gate blocks cross-user reuse end-to-end (the owner is served, a non-owner on the same query is refused). The measured per-request authorization cost is $C_a \approx 3\cdot10^{-4}$~ms against a generation cost $C_g$ of hundreds of ms, i.e. $C_a/C_g \approx 10^{-6}$---far to the left of every break-even in Figure~2. The ratios below are the \emph{cache-hit-path} speedup (generation latency $\div$ hit latency), not the end-to-end workload speedup: at an 83.3\% hit rate the request-weighted end-to-end speedup is bounded by $1/(1 - 0.833) \approx 6\times$ even with zero-cost hits, and the hit-path ratio grows with model size because the hit path is model-independent:

\begin{table}[t]
\centering
\small
\setlength{\tabcolsep}{4pt}
\begin{tabular}{lrrr}
\toprule
model & gen.\ $C_g$ & hit latency & hit-path speedup \\
\midrule
Qwen2.5-0.5B & 401 ms  & 3.71 ms & $\sim$112$\times$ \\
Qwen2.5-1.5B & 752 ms  & 3.47 ms & $\sim$214$\times$ \\
Qwen2.5-3B   & 1223 ms & 3.42 ms & $\sim$358$\times$ \\
Qwen2.5-7B   & 2299 ms & 3.79 ms & $\sim$602$\times$ \\
\bottomrule
\end{tabular}
\caption{Prototype \emph{cache-hit-path} latency, authorized hit versus fresh generation, by model size (single node; latencies are a single-box proxy, not a distributed serving claim, and not an end-to-end workload speedup). The hit path is model-independent, so a larger generator widens the per-hit gap. These are systems numbers for the cost premise only; the paper's safety results do not depend on them.}
\end{table}

\textbf{Reproducibility.} All numbers come from the harness code, not estimates. Query workload: QQP (\texttt{SetFit/qqp}), MRPC, PAWS, 20k probes; encoder \texttt{all-MiniLM-L6-v2}; HIT threshold 0.80 (swept 0.70--0.90). ACLs from the \emph{Les Mis\'erables} co-appearance graph under a modularity partition; 300--500 users, 5000 docs, 2000 entries, 4 sources per answer (3 for coverage). Permission sensitivity swept $\{0,.25,.5,.75,1\}$; provenance dropout per-source i.i.d.\ over $\{0,1,5,10,25,50\}\%$; 200k requests per config; 8 seeds (intervals in text). Revocation: a concurrent stream with a monotonic per-ACL version, pinned by an executable test suite (versioned policy serves zero stale grants; unversioned/TTL leak with rate and window). The loss-mechanism sweep (Figure~1), the break-even model (Figure~2, Table~3), and the end-to-end prototype (Table~4) are produced by standalone harness modules and regenerate the figures from their CSV outputs, so the figures stay in sync with the code.

\section{Related work}
\textbf{Semantic answer caching.} Semantic caches embed a question, retrieve a near neighbor, and reuse its answer; GPTCache~[1] uses a static global threshold and verified semantic caching~[2] learns a per-entry threshold to hold an error bound. Computation-reuse caches (paged-attention KV caching~[3], prompt-prefix caching) reuse model state below the decision layer and are complementary. Recent semantic-cache safety work targets different threats (cache \emph{poisoning}, multi-user \emph{sharing} for edge efficiency). All decide reuse on similarity within a single security context; none conditions reuse on the consuming user's authorization over the answer's sources. This work takes verified semantic caching as the baseline and adds the permission dimension.

\textbf{Access control for retrieval-augmented generation.} RAG~[4, 5] motivates authorization, and a recent line adds per-user access control to the pipeline, governing \emph{what is retrieved and generated for a fresh answer} per user. The closest prior work gates \emph{cached reuse} itself: Safe and Sufficient Caching~[6] caches evidence chunks with per-chunk provenance (ACL and version hash) and gates access-control and freshness before a chunk re-enters retrieval, the first to treat cache-reuse validity as an access-control constraint; our permission gate is the same principle. The difference is the reuse target: SSC reuses \emph{evidence} and regenerates per user, so an unauthorized chunk is filtered before generation; this work reuses the \emph{generated answer}, whose restricted content is already in the served text and cannot be filtered downstream. Answer-level reuse is the harder case SSC's evidence-level gate does not address. Multi-tenant serving isolates \emph{tenants}; the concern here is finer-grained per-user reuse within one shared cache.

\textbf{Positioning.} Semantic caching and RAG access control have been studied separately. Answer-level reuse is not a corollary of [6]: evidence-level reuse filters an unauthorized chunk before generation, so provenance completeness is not load-bearing there; answer-level reuse has no downstream filter, so complete provenance becomes the assumption the whole guarantee rests on---precisely what we characterize. Relative to [6], the contribution is less the gate than the \emph{safety characterization}: the threat model, Propositions~1--2, the measured ACL-group boundary, and the revocation consistency boundary (Section 2.4).

\section{Limitations and future work}
The evaluation is a controlled simulation with a correlated access-control model, validated on two real signals (a sharing-graph topology and an earned-hit query workload) on which the guarantee is unchanged, and on a single-node end-to-end prototype (Table~4) confirming the cost premise. The primary external-validity gap is that no public corpus couples real queries to real permissioned provenance, so the join from a query cluster to its sources' access-control state is an overlay, not observed; a production query+sharing stream is future work. The gate assumes faithful provenance capture (the fail-open mode of Table~2 is why), and the fingerprint's benefit depends on audience concentration measured in simulation, not yet at production scale. The prototype measures the hit-path cost on a single box; a distributed deployment measuring provenance-keyed freshness and an online error-rate bound under an imperfect judge is future work.


\begin{thebibliography}{9}
\bibitem{b1} Fu Bang. 2023. GPTCache: An Open-Source Semantic Cache for LLM Applications Enabling Faster Answers and Cost Savings. In NLP-OSS @ EMNLP 2023, 212--218.
\bibitem{b2} L.\ G.\ Schroeder, A.\ Desai, A.\ Cuadron, et al. 2025. vCache: Verified Semantic Prompt Caching. arXiv:2502.03771.
\bibitem{b3} W.\ Kwon, Z.\ Li, S.\ Zhuang, Y.\ Sheng, et al. 2023. Efficient Memory Management for Large Language Model Serving with PagedAttention. In SOSP '23, 611--626.
\bibitem{b4} P.\ Lewis, E.\ Perez, A.\ Piktus, V.\ Karpukhin, et al. 2020. Retrieval-Augmented Generation for Knowledge-Intensive NLP Tasks. In NeurIPS 2020, 9459--9474.
\bibitem{b5} V.\ Karpukhin, B.\ O\u{g}uz, S.\ Min, P.\ Lewis, et al. 2020. Dense Passage Retrieval for Open-Domain Question Answering. In EMNLP 2020, 6769--6781.
\bibitem{b6} A.\ Verma, S.\ Pillai, S.\ Das, and D.\ Gupta. 2026. Safe and Sufficient Caching: Validated Evidence Reuse for Production Retrieval-Augmented Generation. In EMNLP 2026 Industry Track, 1272--1279.
\bibitem{b7} W.\ B.\ Dolan and C.\ Brockett. 2005. Automatically Constructing a Corpus of Sentential Paraphrases. In IWP 2005.
\bibitem{b8} Y.\ Zhang, J.\ Baldridge, and L.\ He. 2019. PAWS: Paraphrase Adversaries from Word Scrambling. In NAACL-HLT 2019, 1298--1308.
\bibitem{b9} Quora. 2017. Quora Question Pairs (QQP).
\end{thebibliography}
\end{document}